\documentclass[fleqn]{article}
\usepackage[LGR,T1]{fontenc}
\usepackage[margin=1.2in]{geometry}
\usepackage{mathtools}
\usepackage{amssymb}
\usepackage{newtxtext}
\usepackage{newtxmath}
\usepackage{microtype}
\usepackage[colorlinks=true,linkcolor=blue!50!black,citecolor=blue!50!black,urlcolor=blue!50!black]{hyperref}
\usepackage[most]{tcolorbox}
\usepackage{tikz}
\usetikzlibrary{feynmangraphz}
\tcbuselibrary{listings}
\newtcblisting{fmgexample}[1]{
 enhanced,listing side text,righthand width=#1,
 listing options={basicstyle=\ttfamily\footnotesize},
 colback=gray!4,colframe=gray!50,boxrule=0.4pt,arc=1pt,
 left=4pt,right=4pt,top=2pt,bottom=2pt,
 segmentation style={gray!50},
 halign lower=center,valign lower=center,
}

\usepackage{acro}
\usepackage[noabbrev]{cleveref}
\usepackage[table]{xcolor}

\makeatletter
\g@addto@macro\bfseries{\boldmath}
\makeatother
\allowdisplaybreaks

\newcommand{\pkg}[1]{\texttt{#1}}

\DeclareAcronym{QCD}{
  short = QCD,
  long = quantum chromodynamics,
  pdfcomment = quantum chromodynamics
}

\DeclareAcronym{CTAN}{
  short = CTAN,
  long = Comprehensive \TeX\ Archive Network,
  pdfcomment = Comprehensive TeX Archive Network
}

\AddToHook{cmd/appendix/before}{\crefalias{section}{appendix}}
\begin{document}

\newcommand{\mytitle}{Drawing Feynman Diagrams with the Ti\textit{k}Z Library \texttt{feynmangraphz}}
\title{\mytitle}

\begin{titlepage}
\vspace*{1.0cm}

\begin{flushright}
UCI--TR--2026--25%
\\
\end{flushright}

\vspace*{2cm}

\begin{center}
\begin{minipage}{0.75\textwidth}
\centering\Large\sffamily\bfseries\linespread{1.3}\selectfont\mytitle\par
\end{minipage}

\vspace{1cm}

\renewcommand*{\thefootnote}{\fnsymbol{footnote}}

\textbf{%
Michael Ratz\footnote{mratz@uci.edu}
}
\\[8mm]
\textit{\small Department of Physics and Astronomy, University of California, Irvine, CA 92697-4575 USA}
\end{center}

\vspace*{1cm}

\begin{abstract}
    This article describes \pkg{feynmangraphz}, a Ti\textit{k}Z library for drawing Feynman diagrams. 
    The diagrams compile with pdf\LaTeX, so that their \LaTeX\ sources can be included in arXiv submissions.
    The library provides propagator styles for fermions, scalars, ghosts, photons, gauge bosons and gluons.
    Arrows on curved propagators and momentum arrows bend along the propagators.
    The fermion flow of diagrams with Majorana fermions can be indicated by a single key.
    The library is available from the \ac{CTAN}.
\end{abstract}
\end{titlepage}
\setcounter{footnote}{0}

\section{Introduction}
\label{sec:Introduction}

\LaTeX\ has various excellent tools to draw Feynman diagrams.
Perhaps the most notable examples are the \pkg{feynmf}/\pkg{feynmp} \cite{Ohl:1995kr} and \pkg{tikz-feynman} \cite{Ellis:2016jkw} packages.
The former is a well-established package based on \textsc{Metafont}/\textsc{MetaPost}, and continues to provide us with some of the arguably most appealing diagrams.
In particular, it features automatic layout and bent arrows.
However, uploading and processing its source files on the arXiv may be somewhat subtle.
\pkg{tikz-feynman} is based on Ti\textit{k}Z \cite{Tantau:pgfmanual}, and uses graph drawing algorithms to automate the construction of the diagrams.
These algorithms require Lua\LaTeX, which is currently not among the \TeX\ processors offered by the arXiv.
Therefore, the \LaTeX\ source of such diagrams cannot be compiled on the arXiv.\footnote{At the time of writing, the arXiv's \TeX\ installation does not contain the \pkg{feynmangraphz} library either.
\Cref{sec:Availability} explains how to submit papers that use it.}
Moreover, the layout algorithms of \pkg{tikz-feynman} are not designed for Feynman diagrams.
In practice, one may therefore have to design the layout of more sophisticated diagrams by hand anyway.
\pkg{tikz-feynhand} \cite{Dohse:2018vqo} is a Ti\textit{k}Z-based package that does not rely on Lua\LaTeX, yet one may argue that the resulting diagrams are not quite as appealing as the ones obtained with \pkg{feynmf}/\pkg{feynmp}.

The aim of the \pkg{feynmangraphz} library \cite{Ratz:feynmangraphzCTAN} is to provide the user with a tool that compiles with pdf\LaTeX, is customizable and supports bent arrows, momentum arrows, fermion flow and crossings.
The library does not come with sophisticated layout routines, the rationale being that for sufficiently complicated diagrams the standard algorithms fail anyway.
Rather, it offers a simple layout mechanism for the vertices and external states, and leaves the rest to standard Ti\textit{k}Z constructions.

In this article we describe the main features of the library by means of examples.
In \Cref{sec:Basic_Usage} we explain how a diagram is set up.
\Cref{sec:Features} describes curved propagators, momentum arrows, fermion flow and crossings.
Finally, \Cref{sec:Availability} explains how to obtain the library.
All keys are documented in the manual that comes with the library.

\section{Basic Usage}
\label{sec:Basic_Usage}

The library gets loaded with \lstinline|\usetikzlibrary{feynmangraphz}|.
It loads the \pkg{spath3} library \cite{Stacey:spath3} as well as several Ti\textit{k}Z libraries.
In order to install the keys of the library in a picture, one has to use the \lstinline|fmg| style.
The reason for this design choice is that otherwise loading the library would overwrite styles like \lstinline|photon| of other packages, such as \pkg{tikz-feynman}.

\lstinline|fmg| accepts further keys.
The \lstinline|simple layout| key expects a list that contains the nodes of the diagram at each step from left to right.
The nodes of one step get distributed vertically.
Nodes whose names contain a \lstinline|v| are vertices, and are marked by dots.
Labels may be added to the names after a slash.
The propagators then get drawn with the usual \lstinline|\graph| syntax of Ti\textit{k}Z.
The following example shows a diagram for $e^+\,e^-\to\mu^+\,\mu^-$.

\begin{fmgexample}{6.5cm}
\begin{tikzpicture}[fmg={hsep=2,vsep=3,
  simple layout={{i1/$e^-$,i2/$e^+$},v1,v2,
   {f1/$\mu^-$,f2/$\mu^+$}}}]
 \graph{i1 --[charged fermion] v1
   --[charged fermion] i2,
  v1 --[photon,"$\gamma$"'] v2,
  f2 --[charged fermion] v2
   --[charged fermion] f1};
\end{tikzpicture}
\end{fmgexample}

\lstinline|hsep| and \lstinline|vsep| set the horizontal and vertical distances between the nodes.
Edge labels get added with the \pkg{quotes} syntax of Ti\textit{k}Z, where the prime moves the label to the other side.
One does not have to rely on \lstinline|simple layout|.
Rather, one may also place the vertices by hand and draw the propagators with standard Ti\textit{k}Z paths.

\section{Features}
\label{sec:Features}

\subsection{Curved Propagators and Momentum Arrows}
\label{subsec:Curved_Propagators}

Momenta get attached to the propagators with the \lstinline|momentum| and \lstinline|momentum'| keys, where the primed version swaps the side.
Adding \lstinline|<-| to the options of a momentum reverses its direction.
The arrows of the propagators of charged particles are curved if the propagator lines are, and so are the momentum arrows.
The photon wiggles are complete, that is, without straight segments, also for curved paths.
The following example shows a vertex correction with a virtual photon.

\begin{fmgexample}{5.5cm}
\begin{tikzpicture}[fmg={simple layout={i1/$Z$,
   v1,{v2,v3},{f1/$f$,a1,f2/$\bar f$}}}]
 \graph{i1 --[gauge boson,
    momentum={"$P$"}] v1,
  v2 --[bend left,photon,"$\gamma$"',
    momentum={"$k$"}] v3,
  f2 --[charged fermion,
    momentum={"$q$",<-}] v3
   --[charged fermion,
    momentum={"$q-k$",<-}] v1
   --[charged fermion,
    momentum={"$p+k$"}] v2
   --[charged fermion,
    momentum={"$p$"}] f1};
\end{tikzpicture}
\end{fmgexample}

Here \lstinline|a1| is an auxiliary node, which does not get drawn.
Replacing \lstinline|photon| by \lstinline|gluon| gives the corresponding \ac{QCD} diagram.

\subsection{Fermion Flow}
\label{subsec:Fermion_Flow}

In diagrams with Majorana fermions or fermion-number-violating vertices, the arrows of the charged propagators do not define a continuous orientation of the fermion chains.
One then chooses a fermion flow \cite{Denner:1992me}, and indicates it by separate arrows next to the propagators.
The \lstinline|fermion flow through| key draws such an arrow for a chain that passes through a vertex.
It draws one continuous arc on the inner side of the bend.
The arc starts parallel to the first propagator and ends parallel to the second one, and carries a bent arrow tip.

\begin{fmgexample}{5cm}
\begin{tikzpicture}[fmg={hsep=2.2,vsep=3.2,
  simple layout={i/$\phi_i$,v,
   {f1/$\psi_j$,f2/$\psi_k$}}}]
 \graph{i --[charged scalar] v,
  {f1,f2} --[charged fermion] v,
  f2 --[fermion flow through=v] f1};
\end{tikzpicture}
\end{fmgexample}

Here the arrows of the two fermion lines point towards the vertex, while the fermion flow runs from $\psi_k$ to $\psi_j$.
Choosing the opposite fermion flow amounts to exchanging \lstinline|f1| and \lstinline|f2| in the last edge.

\subsection{Crossings}
\label{subsec:Crossings}

When two propagators cross without interacting, one may want to open a gap in the line that passes below.
The line above gets saved with \lstinline|crossing path|, and the line below gets drawn with \lstinline|jump|.

\begin{fmgexample}{5cm}
\begin{tikzpicture}[fmg={crossing gap=4pt}]
 \draw[photon,crossing path=ph]
  (0,0) to (3,2);
 \path[crossing path=fe] (0,2) to (3,0);
 \draw[charged fermion={position=0.25},
  jump={fe}{ph}];
\end{tikzpicture}
\end{fmgexample}

\section{Availability}
\label{sec:Availability}

The \pkg{feynmangraphz} library is available from the \ac{CTAN} at \url{https://ctan.org/pkg/feynmangraphz}, together with a manual that documents all keys.
It is distributed under the \LaTeX\ Project Public License, version 1.3c or later.
The source code is maintained at \url{https://github.com/michaelratz/feynmangraphz}, where bugs and feature requests can be reported.
The \TeX\ installation of the arXiv does not contain the library yet.
There are two ways to submit a paper that uses it.
One can include the file \texttt{tikzlibraryfeynmangraphz.code.tex} in the submission, next to the main \LaTeX\ file.
The packages it relies on, that is, Ti\textit{k}Z, \pkg{spath3} and \pkg{tikz-nfold}, are part of the \TeX\ Live installations of the arXiv.
Alternatively, one can compile each diagram into a separate PDF file, for instance with the \pkg{standalone} class, and include these files with \lstinline|\includegraphics|.

\bibliographystyle{utphys}
\bibliography{feynmangraphz}

\providecommand{\href}[2]{#2}\begingroup\raggedright\begin{thebibliography}{1}

\bibitem{Ohl:1995kr}
T.~Ohl, ``{Drawing Feynman diagrams with Latex and Metafont},''
  \href{http://dx.doi.org/10.1016/0010-4655(95)90137-S}{{\em Comput. Phys.
  Commun.} {\bfseries 90} (1995) 340--354},
  \href{http://arxiv.org/abs/hep-ph/9505351}{{\ttfamily arXiv:hep-ph/9505351}}.

\bibitem{Ellis:2016jkw}
J.~Ellis, ``{TikZ-Feynman: Feynman diagrams with TikZ},''
  \href{http://dx.doi.org/10.1016/j.cpc.2016.08.019}{{\em Comput. Phys.
  Commun.} {\bfseries 210} (2017) 103--123},
  \href{http://arxiv.org/abs/1601.05437}{{\ttfamily arXiv:1601.05437
  [hep-ph]}}.

\bibitem{Tantau:pgfmanual}
T.~Tantau, {\em {The TikZ and PGF Packages. Manual for Version 3.1.11a}}, 2025.
\newblock \url{https://ctan.org/pkg/pgf}.

\bibitem{Dohse:2018vqo}
M.~Dohse, ``{TikZ-FeynHand: Basic User Guide},''
  \href{http://arxiv.org/abs/1802.00689}{{\ttfamily arXiv:1802.00689 [cs.OH]}}.

\bibitem{Ratz:feynmangraphzCTAN}
M.~Ratz, {\em {The feynmangraphz library}}, 2026.
\newblock \url{https://ctan.org/pkg/feynmangraphz}.

\bibitem{Stacey:spath3}
A.~Stacey, {\em {The spath3 package}}, 2024.
\newblock \url{https://ctan.org/pkg/spath3}.

\bibitem{Denner:1992me}
A.~Denner, H.~Eck, O.~Hahn, and J.~K\"ublbeck, ``{Compact Feynman rules for
  Majorana fermions},''
  \href{http://dx.doi.org/10.1016/0370-2693(92)91045-B}{{\em Phys. Lett. B}
  {\bfseries 291} (1992) 278--280}.

\end{thebibliography}\endgroup

\end{document}